\documentclass[12pt]{article}
\usepackage{amssymb}
\usepackage{amsmath,amsthm}
\allowdisplaybreaks
\usepackage{amsfonts}
\usepackage{graphicx}
\usepackage{braket}
\usepackage{rotating}
\usepackage{graphics}
\usepackage{indentfirst}
\usepackage{booktabs}
\usepackage{array}
\usepackage{dcolumn}
\usepackage{bm}
\usepackage{pgfplots}
\pgfplotsset{compat=1.17}
\usepackage{caption}
\usepackage{float}
\usepackage[colorlinks=true
  ,urlcolor=blue
  ,anchorcolor=blue
  ,citecolor=cyan
  ,filecolor= magenta
  ,linkcolor= magenta
  ,menucolor= magenta
  ,linktocpage=true
  ,pdfproducer=medialab
  ,pdfa=true
]{hyperref}
\usepackage[capitalize]{cleveref}

\crefname{figure}{Fig.}{Figs.}
\Crefname{figure}{Figure}{Figures}
\crefname{table}{Table}{Tables}
\Crefname{table}{Table}{Tables}
\crefname{equation}{Eq.}{Eqs.}
\Crefname{equation}{Equation}{Equations}

\newcommand{\pacs}[1]{}

\begin{document}

\title{\textbf{Inflationary Dynamics of a Generalized Plateau Potential: Slow-Roll Predictions and CMB Constraints}}

\author{Feyzollah Younesizadeh$^{a}$\thanks{Corresponding author: \href{mailto:fyounesizadeh@aut.ac.ir}{fyounesizadeh@aut.ac.ir}}
\ and Younes Younesizadeh$^{b}$\thanks{\href{mailto:yyounesi@aut.ac.ir}{yyounesi@aut.ac.ir}}\\[4pt]
$^{a,b}$Department of Physics, Amirkabir University of Technology (Tehran Polytechnic),\\
P.O. Box 15875-4413, Tehran, Iran}
\date{}
\maketitle

\begin{abstract}
We study a canonical single-field inflationary model with the generalized plateau potential
$V(\phi)=V_0\left[1-\exp\left(-({\beta\phi^m-1})/({\beta\phi^m+1})\right)\right]^{2n}$.
The potential approaches a constant at large field values, though the approach is algebraic rather than exponential as in the Starobinsky model. We derive the potential slow-roll parameters together with the observables $n_s$, $r$, $\alpha_s$, $\beta_s$, and the local non-linearity parameter $f_{\rm NL}^{\rm local}$, and we determine the horizon-crossing field value from the number-of-e-folds condition. For $n=m=1$, $N=50$--$60$, and $\beta\in[0.1,0.9]$, the corrected solutions give $r\in[0.0147,0.0707]$ and $n_s\in[0.9664,0.9760]$; for $n=2$, $m=1$, they give $r\in[0.0233,0.1169]$ and $n_s\in[0.9603,0.9750]$. We compare these predictions with the Planck 2018, BICEP/Keck, and ACT DR6 constraints. We also compare the model with Starobinsky and $\alpha$-attractor plateau inflation, while emphasizing that the present construction is a canonical phenomenological potential rather than an explicit attractor or ultraviolet completion. Our analysis characterizes how the inflationary observables depend on $n$, $m$, $\beta$, and $N$, and it provides a basis for a subsequent likelihood analysis as well as for a more complete treatment of reheating and primordial non-Gaussianity.
\end{abstract}

\begin{flushleft}
\end{flushleft}


\thispagestyle{empty}
\clearpage

\section{Introduction}

Cosmic inflation is now the leading paradigm for explaining the large-scale homogeneity and structure of the universe \cite{Guth1981}-\cite{Linde1990}. It posits a period of accelerated expansion in the very early universe, driven by a scalar field---the inflaton---with a suitable potential energy. During this epoch, quantum fluctuations of the inflaton field are stretched to cosmological scales, generating the primordial density perturbations that subsequently seed the formation of galaxies and large-scale structure \cite{Mukhanov1981}-\cite{Starobinsky1982}. This framework addresses the horizon, flatness, and monopole problems at once, and it provides a natural mechanism for the origin of primordial inhomogeneities.

Observational support for the inflationary paradigm has grown considerably over the past two decades. Measurements of the cosmic microwave background (CMB) radiation by experiments such as Planck \cite{Planck2020}-\cite{Planck:2020c}, the Atacama Cosmology Telescope (ACT) \cite{ACT:2023a}-\cite{ACT2020}, and the South Pole Telescope (SPT) \cite{SPT2021} have provided increasingly precise constraints on the primordial power spectrum. The spectral index $n_s$ is now measured at the percent level, and upper bounds have been placed on the tensor-to-scalar ratio $r$, which quantifies the amplitude of primordial gravitational waves. More recent high-resolution CMB measurements, particularly those from ACT and SPT, have refined these constraints further through detailed observations of the damping tail; in some analyses, they mildly favour a slightly higher value of $n_s$ than Planck-only determinations. Taken together, these measurements place increasingly tight constraints on the scalar tilt and tensor amplitude, and they therefore help discriminate among inflationary potentials with different asymptotic behaviours. Potentials with a plateau, in particular, provide a useful benchmark class, since they can naturally produce a red scalar tilt together with a comparatively suppressed tensor amplitude.

Despite these advances, the exact form of the inflaton potential remains unknown. A wide range of inflationary models has been proposed, from simple monomial potentials $V(\phi) \propto \phi^n$ to more elaborate forms motivated by particle physics and string theory \cite{Lyth1999}-\cite{Baumann2009}. Single-field inflationary models remain attractive for their conceptual economy and their predictive capacity. The shape of the inflaton potential governs the field dynamics and determines the amplitude and scale dependence of the primordial power spectrum. In the slow-roll regime, the inflationary observables are controlled by a hierarchy of slow-roll parameters, and each model makes its own predictions for $n_s$ and $r$. Precision CMB measurements therefore offer a direct way to test these different classes of potentials.

It is also worth noting that current cosmological observations may hint at physics beyond the minimal canonical single-field framework. A variety of extensions of general relativity have been studied, and they can leave observational signatures distinct from those of standard models. Generalized gravity theories such as $f(R)$ gravity, in which the Einstein--Hilbert action is replaced by a function of the Ricci scalar $R$, offer a rich phenomenology and can modify the inflationary dynamics \cite{Nojiri:2004}-\cite{Younesizadeh:2022}. Similarly, $f(R,T)$ gravity, where the gravitational action depends on both the Ricci scalar $R$ and the trace of the energy--momentum tensor $T$, introduces additional degrees of freedom that can affect the background evolution and the generation of primordial perturbations \cite{Harko:2011}-\cite{Tiwari:2021}. Non-minimal couplings of the inflaton to the Ricci scalar or to the Gauss--Bonnet invariant $\mathcal{G}$ can likewise modify the slow-roll evolution \cite{Koh:2017}-\cite{Younesizadeh:2026xjb}. A Gauss--Bonnet coupling $f(\phi)\mathcal{G}$, for instance, introduces a friction-like term in the inflaton equation of motion, which can generate a positive running of the spectral index and enhance the power spectrum on small scales \cite{Kawai:2020}. In a similar vein, $f(\phi)T$ gravity, where the inflaton couples non-minimally to the trace of the energy--momentum tensor, can produce scale-dependent features in the primordial spectrum \cite{Younesizadeh:2025gl}-\cite{Younesizadeh:2025jap2}. One particularly interesting proposal considers a potential with an asymptotic plateau together with a non-minimal coupling function that obeys an inverse relation with respect to the field; this scenario was examined in Ref.~\cite{Younesizadeh:2026ltl}. These developments broaden the range of inflationary scenarios that can be confronted with observations. The canonical single-field case remains a useful reference because its dynamics are determined entirely by the potential and its derivatives.

Within this broad landscape, potentials with plateau-like features have attracted attention for their compatibility with the Planck 2018 constraints on the scalar spectral index, $n_s = 0.9649 \pm 0.0042$ (68\% CL), and the upper bound on the tensor-to-scalar ratio, $r_{0.002} < 0.056$ (95\% CL) \cite{Aghanim:2018eyx}. The $\alpha$-attractor models \cite{Kallosh:2013hoa}-\cite{Kallosh:2013yoa} and the Starobinsky model \cite{Starobinsky:1980te} provide standard examples of plateau inflation, with predictions for $n_s$ and $r$ that depend on the model and the parameter choice. The precise value of $r$, however, depends on the specific parameters of each model, and current and upcoming CMB experiments such as ACT \cite{Aiola:2020mdv}, the Simons Observatory \cite{Ade:2018xno}, and CMB-S4 \cite{Abazajian:2016yee} aim to probe $r$ with improved sensitivity, potentially distinguishing among different scenarios.

The model we consider here is a deformation of a plateau potential in which the asymptotic approach is algebraic rather than exponential. This difference affects the slow-roll hierarchy at finite field values, even though both constructions approach a constant energy density. The parameter $\beta$ fixes the position of the zero of the potential and sets the field scale associated with the transition to the plateau; the parameter $n$ controls the power of the plateau factor; and the exponent $m$ determines the field dependence of the rational function. In the numerical analysis we restrict ourselves to $m=1$, which allows the effects of $n$ and $\beta$ to be examined separately, while the general $m$ dependence is retained in the analytic expressions.

\begin{figure}[t]
\centering
\includegraphics[width=0.95\linewidth,height=0.50\textheight,keepaspectratio]{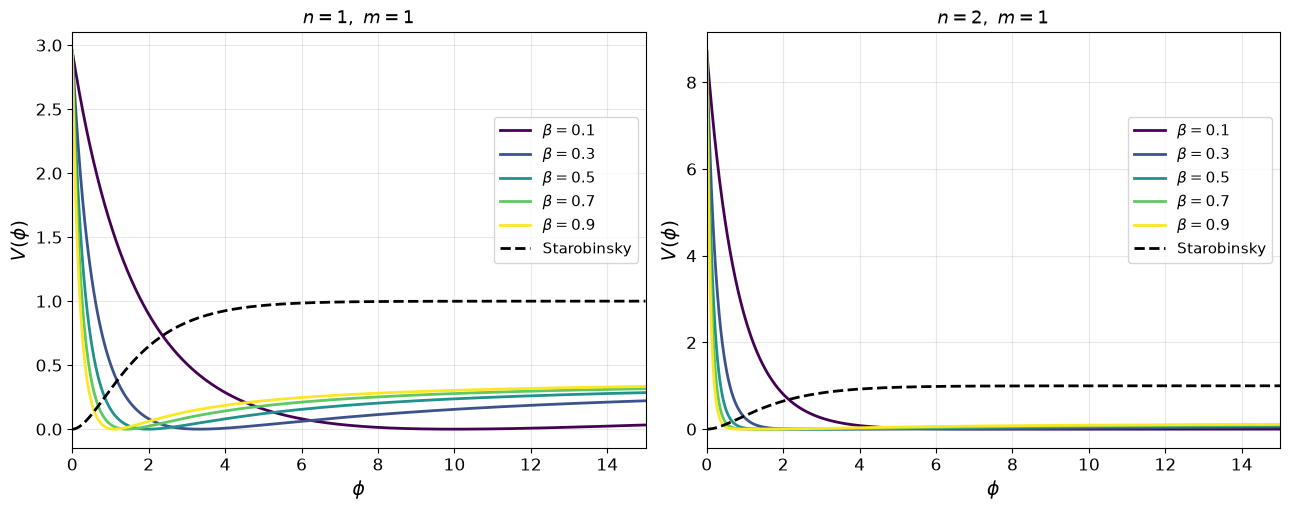}
\caption{
Generalized plateau potential for $V_0=M_{\rm Pl}=1$. The left and right panels show $n=1,m=1$ and $n=2,m=1$, respectively. The solid curves correspond to $\beta=0.1,0.3,0.5,0.7,0.9$; the dashed curve is the Starobinsky potential. The model curves vanish at $\phi=\beta^{-1/m}$ and approach $V_\infty=V_0(1-e^{-1})^{2n}$ algebraically. The inflationary solutions considered in this work lie on the branch $\phi>\beta^{-1/m}$.
}
\label{fig:potential}
\end{figure}

In this paper, we introduce and analyze a generalized potential of the form
\begin{equation}
V(\phi) = V_0 \left[1 - \exp\left(-\frac{\beta\phi^m - 1}{\beta\phi^m + 1}\right)\right]^{2n},
\label{eq:main_potential}
\end{equation}
which approaches a constant plateau for $\phi\to\infty$. It is worth noting that the potential does not vanish at the origin: for $\beta\phi^m\ll1$ one finds $V(0)=V_0(1-e)^{2n}$. The potential also has a zero at $\beta\phi^m=1$, where the quantity $X$ defined below vanishes. These features determine the branch structure that is relevant to the numerical analysis. We introduce the model here as a phenomenological canonical potential; possible ultraviolet motivations are discussed separately and are not assumed in deriving the inflationary predictions.

A distinctive feature of our model is the way in which it reaches the plateau. Comparing with the Starobinsky potential,
\begin{equation}
V_S(\phi) = V_0 \left(1 - e^{-\sqrt{2/3}\,\phi/M_P}\right)^2,
\end{equation}
we note that both have an asymptotically flat plateau, but the transition dynamics differ. Starobinsky's exponential argument is linear in $\phi$, so the approach to the plateau is exponential. The present model instead approaches its limiting value through inverse powers of the field. A visual comparison of the two potentials is shown in \cref{fig:potential}. Several features of \cref{fig:potential} are worth emphasizing. Each model curve vanishes at $\phi=\beta^{-1/m}$, so increasing $\beta$ shifts the location of this zero toward smaller field values while leaving the asymptotic plateau unchanged. The plateau height $V_\infty=V_0(1-e^{-1})^{2n}$ depends only on the exponent $n$ and not on $\beta$: the left panel ($n=1$) approaches $V_\infty\simeq 0.40$, whereas the right panel ($n=2$) approaches $V_\infty\simeq 0.16$. The Starobinsky potential, shown as a dashed curve in both panels for comparison, reaches $V_0=1$ exponentially fast, whereas the model curves approach their plateau algebraically. The inflationary trajectory we analyse lies entirely on the branch $\phi>\beta^{-1/m}$, to the right of the zero; the region $\phi<\beta^{-1/m}$ is not used in the numerical calculation.

Our analysis focuses on the slow-roll dynamics. We derive analytical expressions for the inflationary observables $n_s$, $r$, and their scale dependence, and we compute these quantities as functions of the model parameters $n$, $m$, $\beta$, and the number of e-folds $N$. The numerical results show how the tensor amplitude and scalar tilt vary across the chosen parameter grid, and they indicate which portions of that grid lie below or above representative current tensor limits.

The paper is organized as follows. In Section~\ref{sec:slowroll} we introduce the theoretical framework and derive the slow-roll parameters, the number of e-folds, and the inflationary observables. In Section~\ref{sec:results} we present our numerical results and compare them with observational data from Planck 2018 and ACT. Section~\ref{sec:motivation} discusses the theoretical interpretation of the model and its relation to more fundamental frameworks. Section~\ref{sec:conclusions} contains our conclusions and an outlook.

\section{Slow-Roll Dynamics}
\label{sec:slowroll}

\subsection{The Potential and Its Properties}

We consider a single scalar field $\phi$ with canonical kinetic term, minimally coupled to gravity, described by the action
\begin{equation}
S = \int d^4x \sqrt{-g} \left[ \frac{M_{\rm Pl}^2}{2} R - \frac{1}{2} g^{\mu\nu} \partial_\mu \phi \partial_\nu \phi - V(\phi) \right],
\end{equation}
where $M_{\rm Pl} = 1/\sqrt{8\pi G} \simeq 2.435 \times 10^{18}$ GeV is the reduced Planck mass. Throughout this work we set $M_{\rm Pl} = 1$ for simplicity.

The potential is given by \eqref{eq:main_potential}. The parameters $n$ and $m$ are positive real numbers, and $\beta$ is a positive parameter controlling the shape of the potential. On the inflationary branch $\phi>\beta^{-1/m}$ one has $X>0$, hence $1-e^{-X}>0$, and the potential is real and positive for all positive real $n$. On the other branch $\phi<\beta^{-1/m}$ one has $X<0$, so that $1-e^{-X}<0$ and the potential is real only for suitable rational values of $2n$; this branch is outside the intended domain of the phenomenological construction and is not used in the numerical analysis. Throughout the remainder of this work, all field values are understood to lie on the inflationary branch $\phi>\beta^{-1/m}$.

For $m=1$ and $n=1$, the potential simplifies to
\begin{equation}
V(\phi) = V_0 \left[1 - \exp\left(-\frac{\beta\phi - 1}{\beta\phi + 1}\right)\right]^2.
\label{eq:simplified_potential}
\end{equation}

Several limits of this potential are worth recording. In the limit $\phi \to 0$, we have
\begin{equation}
\frac{\beta\phi^m - 1}{\beta\phi^m + 1} \simeq -1 + 2\beta\phi^m,
\end{equation}
so that
\begin{equation}
V(\phi) \simeq V_0 \left[1 - e^{1 - 2\beta\phi^m}\right]^{2n} \simeq V_0 (1 - e)^{2n} + \cdots,
\end{equation}
which is non-zero at the origin. In the large field limit $\phi \to \infty$, on the other hand, we have
\begin{equation}
\frac{\beta\phi^m - 1}{\beta\phi^m + 1} \to 1 - \frac{2}{\beta\phi^m},
\end{equation}
so that
\begin{equation}
V(\phi) \to V_0 \left[1 - \exp\left(-1 + \frac{2}{\beta\phi^m}\right)\right]^{2n} \to V_0 \left[1 - e^{-1}\right]^{2n} \simeq \text{constant}.
\end{equation}
The potential therefore asymptotes to a constant plateau for large $\phi$, which is suitable for slow-roll inflation. For later reference, the potential vanishes at $X=0$, i.e.
\begin{equation}
\beta\phi^m=1,\qquad \phi_0=\beta^{-1/m},
\end{equation}
on the positive real branch. The inflationary trajectory used in the numerical calculation must therefore be specified relative to this point.

The first derivative of the potential, which is needed for the slow-roll parameters, is given by
\begin{equation}
\frac{dV}{d\phi} = V(\phi) \cdot 2n \cdot \frac{1}{1 - e^{-X}} \cdot e^{-X} \cdot \frac{dX}{d\phi},
\end{equation}
where
\begin{equation}
X = \frac{\beta\phi^m - 1}{\beta\phi^m + 1}, \qquad \frac{dX}{d\phi} = \frac{2m\beta\phi^{m-1}}{(\beta\phi^m + 1)^2}.
\end{equation}
Thus,
\begin{equation}
\frac{dV}{d\phi} = V(\phi) \cdot \frac{4nm\beta\phi^{m-1}}{(\beta\phi^m + 1)^2} \cdot \frac{e^{-X}}{1 - e^{-X}}.
\label{eq:first_derivative}
\end{equation}

\subsection{Slow-Roll Parameters and Observable Quantities}

We work in the canonical single-field slow-roll regime and set the reduced Planck mass to unity, $M_{\rm Pl}=1$. At leading order in the slow-roll expansion, the background equations take the form
\begin{align}
\dot{\phi} &\simeq -\frac{V_{,\phi}}{3H},&
H^2 &\simeq \frac{V}{3}.
\end{align}
The potential slow-roll hierarchy is defined by
\begin{align}
\epsilon_V &\equiv \frac{1}{2}\left(\frac{V_{,\phi}}{V}\right)^2,
\label{eq:epsilon}\\
\eta_V &\equiv \frac{V_{,\phi\phi}}{V},
\label{eq:eta}\\
\xi_V^2 &\equiv \frac{V_{,\phi}V_{,\phi\phi\phi}}{V^2},
\label{eq:xi}\\
\sigma_V^3 &\equiv
\frac{V_{,\phi}^{\,2}V_{,\phi\phi\phi\phi}}{V^3}.
\label{eq:sigma}
\end{align}
Inflation persists while $\epsilon_V<1$ and the slow-roll conditions $\epsilon_V\ll1$ and $|\eta_V|\ll1$ are satisfied. The first parameter measures the steepness of the potential, whereas $\eta_V$ characterizes its local curvature. The higher-order parameters $\xi_V^2$ and $\sigma_V^3$ control the scale dependence of the scalar spectrum.

For the potential in \eqref{eq:main_potential}, it is convenient to introduce
\begin{equation}
X(\phi)\equiv
\frac{\beta\phi^m-1}{\beta\phi^m+1}.
\label{eq:X_definition}
\end{equation}
From \eqref{eq:first_derivative} we then obtain
\begin{equation}
\frac{V_{,\phi}}{V}
=
\frac{4nm\beta\phi^{m-1}}
     {(\beta\phi^m+1)^2}
\frac{e^{-X}}{1-e^{-X}}.
\label{eq:Vprime_over_V}
\end{equation}
Consequently, the first potential slow-roll parameter for arbitrary positive $n$ and $m$ is
\begin{equation}
\epsilon_V =
\frac{8n^2m^2\beta^2\phi^{2m-2}e^{-2X}}
     {(\beta\phi^m+1)^4(1-e^{-X})^2}.
\label{eq:epsilon_general}
\end{equation}
For the benchmark choice $m=1$ and $n=1$, this becomes
\begin{equation}
\epsilon_V =
\frac{8\beta^2e^{-2X}}
     {(\beta\phi+1)^4(1-e^{-X})^2},
\qquad
X=\frac{\beta\phi-1}{\beta\phi+1}.
\label{eq:epsilon_m1}
\end{equation}

For the second slow-roll parameter, we define
\begin{equation}
U(\phi)\equiv
\frac{V_{,\phi}}{V}
=
\frac{4nm\beta\phi^{m-1}}
     {(\beta\phi^m+1)^2}
\frac{e^{-X}}{1-e^{-X}}.
\label{eq:U_slowroll}
\end{equation}
It then follows that
\begin{equation}
\eta_V=U^2+U_{,\phi},
\label{eq:eta_compact}
\end{equation}
where
\begin{equation}
U_{,\phi}
=
U\left[
\frac{m-1}{\phi}
-\frac{2m\beta\phi^{m-1}}{\beta\phi^m+1}
-\frac{2m\beta\phi^{m-1}}
       {(\beta\phi^m+1)^2(1-e^{-X})}
\right].
\label{eq:Uprime_general}
\end{equation}
For $m=1$ and $n=1$, this gives
\begin{equation}
\eta_V =
-\frac{8\beta^2
\left[\beta\phi e^X-\beta\phi+2e^X-3\right]}
{(\beta\phi+1)^4(e^X-1)^2}.
\label{eq:eta_m1}
\end{equation}
We use this form in the numerical evaluation of $n_s$ and of the higher-order observables.

The number of e-folds is
\begin{equation}
N(\phi_*)=
\int_{\phi_{\rm end}}^{\phi_*}\frac{V}{V_{,\phi}}\,d\phi,
\label{eq:N_integral}
\end{equation}
where $\epsilon_V(\phi_{\rm end})=1$ and $\phi_*$ denotes horizon crossing. Using \eqref{eq:Vprime_over_V}, the canonical slow-roll relation becomes
\begin{equation}
\frac{V}{V_{,\phi}}
=
\frac{(1+\beta\phi^m)^2\,[e^{X(\phi)}-1]}
{4nm\beta\phi^{m-1}}.
\label{eq:V_over_Vprime_general}
\end{equation}
For $m=1$ and general $n$, this reduces to
\begin{equation}
N=
\frac{1}{4n\beta}
\int_{\phi_{\rm end}}^{\phi_*}
(\beta\phi+1)^2\,[e^{X(\phi)}-1] \,d\phi.
\label{eq:N_m1_integral_correct}
\end{equation}
This form is important for reproducibility: the factor multiplying the polynomial is $e^X-1$, not $e^X/(e^X-1)$, and the coefficient contains the factor $1/n$. The lower limit at $\phi_{\rm end}$ is retained explicitly throughout the numerical analysis. For $m=1$ and $n=1$, the integral has the closed form
\begin{equation}
N=
\frac{1}{12\beta^2}
\left[
(\beta\phi+1)(\beta^2\phi^2+\beta\phi+2)
e^{1-\frac{2}{\beta\phi+1}}
-4e\,E_1\left(\frac{2}{\beta\phi+1}\right)
-(\beta\phi+1)^3
\right]_{\phi_{\rm end}}^{\phi_*}.
\label{eq:N_m1}
\end{equation}
where
\begin{equation}
E_1(z)\equiv\int_z^\infty\frac{e^{-t}}{t}\,dt
\end{equation}
is the exponential integral. For each parameter set, the roots of $\epsilon_V(\phi)=1$ are identified first. Because the rational argument can generate more than one positive root, the numerical branch must be specified explicitly; we select the root that terminates the same large-field inflationary trajectory on which the horizon-crossing solution lies. The selected root is then used in \eqref{eq:N_m1} to determine $\phi_*$. This branch prescription is essential for reproducibility.

\subsection{Primordial Power Spectrum and Observables}

The primordial scalar perturbations are described by the two-point function of the comoving curvature perturbation $\mathcal{R}$,
\begin{equation}
\left\langle\mathcal{R}(\mathbf{k})
\mathcal{R}(\mathbf{k}')\right\rangle
=
(2\pi)^3\delta^{(3)}(\mathbf{k}+\mathbf{k}')
\frac{2\pi^2}{k^3}\mathcal{P}_{\mathcal R}(k).
\label{eq:P_def}
\end{equation}
For canonical single-field slow-roll inflation, evaluated at horizon crossing $k=aH$, the leading-order scalar spectrum is
\begin{equation}
\mathcal{P}_{\mathcal R}(k)
=
\left.
\frac{1}{12\pi^2}\frac{V^3}{V_{,\phi}^{\,2}}
\right|_{k=aH}
=
\left.
\frac{V}{24\pi^2\epsilon_V}
\right|_{k=aH}.
\label{eq:P_R_slowroll}
\end{equation}
The scalar spectral index is defined through
\begin{equation}
n_s-1\equiv
\frac{d\ln\mathcal{P}_{\mathcal R}}{d\ln k},
\label{eq:ns_def}
\end{equation}
and at first order in the potential slow-roll parameters it reads
\begin{equation}
n_s=1-6\epsilon_V+2\eta_V.
\label{eq:ns_slowroll}
\end{equation}
The tensor spectrum is
\begin{equation}
\mathcal{P}_t(k)
=
\left.\frac{2V}{3\pi^2}\right|_{k=aH},
\label{eq:P_t}
\end{equation}
so that
\begin{equation}
r\equiv
\frac{\mathcal{P}_t}{\mathcal{P}_{\mathcal R}}
=16\epsilon_V.
\label{eq:r_slowroll}
\end{equation}

The running of the scalar spectral index is
\begin{equation}
\alpha_s\equiv\frac{dn_s}{d\ln k}
=
-24\epsilon_V^2+16\epsilon_V\eta_V-2\xi_V^2,
\label{eq:alphas_slowroll}
\end{equation}
while the running of the running is defined by
\begin{equation}
\beta_s\equiv\frac{d\alpha_s}{d\ln k}.
\label{eq:betas_slowroll}
\end{equation}
At slow-roll precision, any spectrum locally of the form $\alpha_s\propto1/N^2$ satisfies the scaling relation
\begin{equation}
\beta_s\simeq\frac{2\alpha_s}{N},
\label{eq:betas_scaling}
\end{equation}
which is exact for monomial potentials and accurate for the plateau potentials to the precision required here. The numerical values quoted below are obtained from this scaling relation evaluated at the numerically determined horizon-crossing field value $\phi_*$. This method is transparent, reproduces the standard flow-equation result at the required precision, and avoids the large cancellation between individual fourth-order slow-roll contributions that affects a direct evaluation of the fourth-order expression.

The quantities $\alpha_s$ and $\beta_s$ quoted below are therefore evaluated at the numerically determined horizon-crossing field value $\phi_*$, with $\beta_s$ obtained from \eqref{eq:betas_scaling}. Instead of displaying the fully expanded symbolic expressions for the higher derivatives---which are lengthy and obscure the structure of the calculation---we retain the full slow-roll dependence through the scaling relation and the analytic potential. The implementation details and the convention for the local non-linearity parameter are summarized in Appendix~\ref{app:explicit}.

For reference, the scale dependence of the scalar spectrum can also be written in the standard pivot expansion
\begin{equation}
\ln\mathcal{P}_{\mathcal R}(k)=\ln A_s+(n_s-1)\ln\frac{k}{k_*}
+\frac{1}{2}\alpha_s\left(\ln\frac{k}{k_*}\right)^2
+\frac{1}{6}\beta_s\left(\ln\frac{k}{k_*}\right)^3+\cdots,
\label{eq:PR_running_expansion}
\end{equation}
which makes explicit that $\alpha_s$ and $\beta_s$ are, respectively, the first and second logarithmic derivatives of the scalar tilt with respect to scale \cite{Martin:2013tda}.

Finally, the scalar amplitude can be used to normalize the potential:
\begin{equation}
A_s\equiv\mathcal{P}_{\mathcal R}(k_*)
=
\left.\frac{V}{24\pi^2\epsilon_V}\right|_{\phi_*}.
\label{eq:As_normalization}
\end{equation}
Thus $V_0$ is fixed once the observed scalar amplitude and the shape parameters are specified. Since $n_s$, $r$, $\alpha_s$, and $\beta_s$ are independent of the overall normalization $V_0$ at the order considered here, we do not fix $V_0$ in \cref{tab:results} and~\cref{tab:results_n2}; it can subsequently be determined for each parameter point by imposing the observed scalar amplitude $A_s$.

\subsection{Primordial Non-Gaussianity}
\label{sec:nonGaussianity}

Beyond the two-point function, primordial non-Gaussianity is characterized by the bispectrum of the curvature perturbation. In a canonical, single-field slow-roll model with a standard Bunch--Davies initial state, the bispectrum is suppressed by slow-roll parameters. Maldacena's cubic-order calculation shows that the squeezed limit is correspondingly small \cite{Maldacena2003}.

For the present calculation we use the standard squeezed-limit local-shape expression
\begin{equation}
f_{\rm NL}^{\rm local} = \frac{5}{12}\left(1-n_s\right)
=\frac{5}{2}\epsilon_V-\frac{5}{6}\eta_V,
\label{eq:fNL_local}
\end{equation}
which follows directly from \eqref{eq:ns_slowroll}. The explicit field-dependent expression obtained after substituting the present potential is given in Appendix~\ref{app:explicit}. The quantity is evaluated at the numerically determined horizon-crossing value $\phi_*$. The numerical column in \cref{tab:results} and~\cref{tab:results_n2} is therefore labeled $f_{\rm NL}^{\rm local}$ throughout.

We stress that this quantity is not an equilateral-template amplitude. Local, equilateral, and orthogonal non-Gaussianity correspond to different momentum-space shapes. A full calculation of the equilateral or orthogonal amplitudes would require the complete cubic action and an explicit projection of the resulting bispectrum onto the corresponding template. The present paper restricts itself to the slow-roll local estimate, which is sufficient for the limited diagnostic pursued here.

The resulting values are of order $10^{-3}$--$10^{-2}$ over the parameter range displayed in the tables. This is consistent with the expected slow-roll suppression and should not be interpreted as a full prediction for the primordial bispectrum.

\subsection{Analytical Solution for the Number of E-folds}

For the numerical work we solve the e-fold condition using the canonical slow-roll relation in \eqref{eq:N_integral}. For $m=1$, we introduce
\begin{equation}
X(\phi)=\frac{\beta\phi-1}{\beta\phi+1},
\qquad
\phi=\frac{1+X}{\beta(1-X)},
\qquad
 d\phi=\frac{2}{\beta(1-X)^2}\,dX.
\end{equation}
Since
\begin{equation}
\beta\phi+1=\frac{2}{1-X},
\end{equation}
the e-fold integral becomes
\begin{equation}
N=
\frac{2}{n\beta^2}
\int_{X_{\rm end}}^{X_*}
\frac{e^X-1}{(1-X)^4}\,dX.
\label{eq:N_x_correct}
\end{equation}
This representation retains the correct $1/n$ normalization and provides a useful independent check on the numerical integration in field space.

For $m=1$ and $n=1$, the closed-form antiderivative in terms of the exponential integral is given in \eqref{eq:N_m1}. For $n=1$, differentiating that equation with respect to its upper limit reproduces the integrand in \eqref{eq:N_m1_integral_correct}, which provides an independent analytic consistency check. Here $E_1(z)$ has the definition stated immediately below \eqref{eq:N_m1}.

For the $m=1$, $n=1$ branch, the end-of-inflation condition can equivalently be written in terms of $X_{\rm end}$ as
\begin{equation}
\beta=
\frac{\sqrt{2}\,[e^{X_{\rm end}}-1]}
{(1-X_{\rm end})^2}.
\label{eq:beta_end}
\end{equation}
For each value of $\beta$, all positive roots of $\epsilon_V=1$ are identified first. The physical end point is then selected as the root belonging to the same continuous large-field branch, $\phi>\phi_0=\beta^{-1}$, on which the horizon-crossing solution is located. This prescription prevents a numerical root on a different branch from being used inadvertently in the e-fold integral. The horizon-crossing value $\phi_*$ is finally obtained by solving \eqref{eq:N_m1} for the requested $N$.

The e-fold integral in this form serves as the analytical definition used in the numerical procedure. The branch prescription and numerical details given below allow the tabulated solutions to be reproduced independently.

\section{Numerical Results and Observational Constraints}
\label{sec:results}

\subsection{Predictions for the Case $n=1$, $m=1$}

We now focus on the case $n=1$, $m=1$ with $N=50\to 60$, which provides the most direct comparison with observational data. The results for various values of $\beta$ are summarized in \cref{tab:results}. The field values $\phi_{\rm end}$ and $\phi_*$ are expressed in units of $M_{\rm Pl}$.

\begin{table}[H]
\centering
\caption{Predicted inflationary observables for the potential
$V(\phi)=V_0[1-\exp(-(\beta\phi-1)/(\beta\phi+1))]^2$ with $n=m=1$.
The e-fold condition includes the lower-limit subtraction at $\phi_{\rm end}$.
The runnings and the local non-linearity parameter are evaluated at the numerically determined horizon-crossing
field value. $\beta_s$ is evaluated as $2\alpha_s(N)/N$, which is exact for any spectrum
locally of the form $\alpha_s\propto 1/N^2$ and reproduces the standard
flow-equation result at the precision required here.
The field values $\phi_{\rm end}$ and $\phi_*$ are in units of $M_{\rm Pl}$.}
\label{tab:results}
\begin{tabular}{ccccccccc}
\toprule
$N$&$\beta$ & $\phi_{\rm end}$ & $\phi_*$ & $n_s$ & $r$ & $\alpha_s$ (10$^{-4}$) & $\beta_s$ (10$^{-6}$)&$f_{\rm NL}^{\rm local}$(10$^{-3}$) \\
\midrule
$50$&0.1 & 11.29 & 21.29 & 0.9664 & 0.0707 & $-6.91$ & $-27.6$ & $13.97$\\
$60$&0.1 & 11.29 & 22.18 & 0.9722 & 0.0563 & $-4.78$ & $-15.9$ & $11.57$\\
$50$&0.3 & 4.46 & 12.40 & 0.9691 & 0.0382 & $-6.36$ & $-25.4$ & $12.85$\\
$60$&0.3 & 4.46 & 13.05 & 0.9744 & 0.0301 & $-4.39$ & $-14.6$ & $10.64$\\
$50$&0.5 & 3.02 & 9.99 & 0.9702 & 0.0276 & $-6.10$ & $-24.4$ & $12.40$\\
$60$&0.5 & 3.02 & 10.55 & 0.9753 & 0.0216 & $-4.20$ & $-14.0$ & $10.26$\\
$50$&0.7 & 2.37 & 8.73 & 0.9708 & 0.0221 & $-5.96$ & $-23.8$ & $12.16$\\
$60$&0.7 & 2.37 & 9.23 & 0.9758 & 0.0173 & $-4.10$ & $-13.7$ & $10.07$\\
$50$&0.9 & 1.99 & 7.92 & 0.9712 & 0.0187 & $-5.85$ & $-23.4$ & $11.98$\\
$60$&0.9 & 1.99 & 8.37 & 0.9760 & 0.0147 & $-4.07$ & $-13.6$ & $9.98$\\
\bottomrule
\end{tabular}
\end{table}
The last column reports $f_{\rm NL}^{\rm local}$ from \eqref{eq:fNL_local}. Each row corresponds to a single value of $N$, and the pairs of rows at fixed $\beta$ show the $N=50$ and $N=60$ entries.

Within the tabulated parameter set, increasing $\beta$ is associated with a monotonic decrease of $r$, while $n_s$ increases monotonically with $\beta$. These statements refer to horizon-crossing solutions at fixed $N$ and should not be read as universal fixed-field properties of the potential. The numerical behaviour follows from the combined $\beta$ dependence of the field-space slope, the end point of inflation, and the value of $\phi_*$ selected by the e-fold condition.

\begin{figure}[t]
\centering
\includegraphics[width=0.95\linewidth,height=0.50\textheight,keepaspectratio]{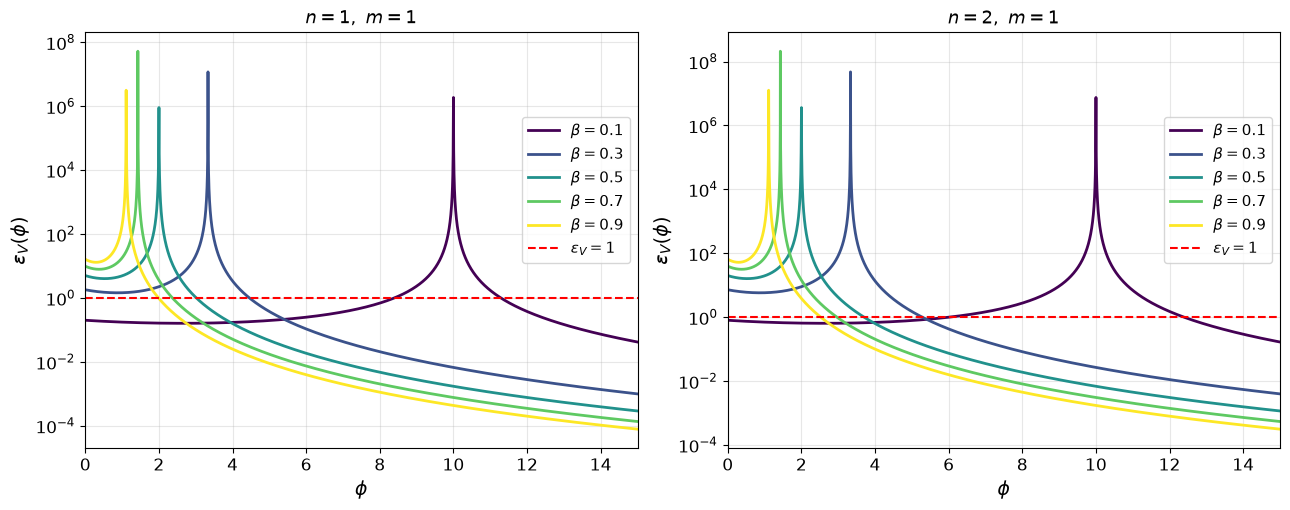}
\caption{%
The potential slow-roll parameter $\epsilon_V(\phi)$ for the parameter sets used in the tables. The left and right panels correspond to $n=1,m=1$ and $n=2,m=1$, respectively; the solid curves show $\beta=0.1,0.3,0.5,0.7,0.9$, and the dashed line denotes $\epsilon_V=1$. The vertical axis is logarithmic. The divergence at $\phi=\beta^{-1/m}$ lies outside the inflationary branch used in the analysis.
}
\label{fig:epsilon_data}
\end{figure}

A complementary view of the same information is provided by \cref{fig:epsilon_data}, which shows $\epsilon_V(\phi)$ for the five values of $\beta$ used in the tables; the left and right panels correspond to the $n=1$ and $n=2$ branches. On the slow-roll branch $\phi>\beta^{-1/m}$, $\epsilon_V$ decreases monotonically with increasing $\beta$ at fixed $\phi$, and the red dashed line $\epsilon_V=1$ marks the end-of-inflation condition that fixes $\phi_{\rm end}$ for each parameter set. The logarithmic vertical axis displays the full dynamical range from the deep slow-roll regime $\epsilon_V\ll1$ down to the exit from inflation. The apparent divergence of each curve at $\phi=\beta^{-1/m}$ reflects the vanishing of the potential at that point and lies outside the branch on which the inflationary solutions are defined; it therefore has no effect on the observables reported in the tables.

\begin{figure}[t]
\centering
\includegraphics[width=0.95\linewidth,height=0.50\textheight,keepaspectratio]{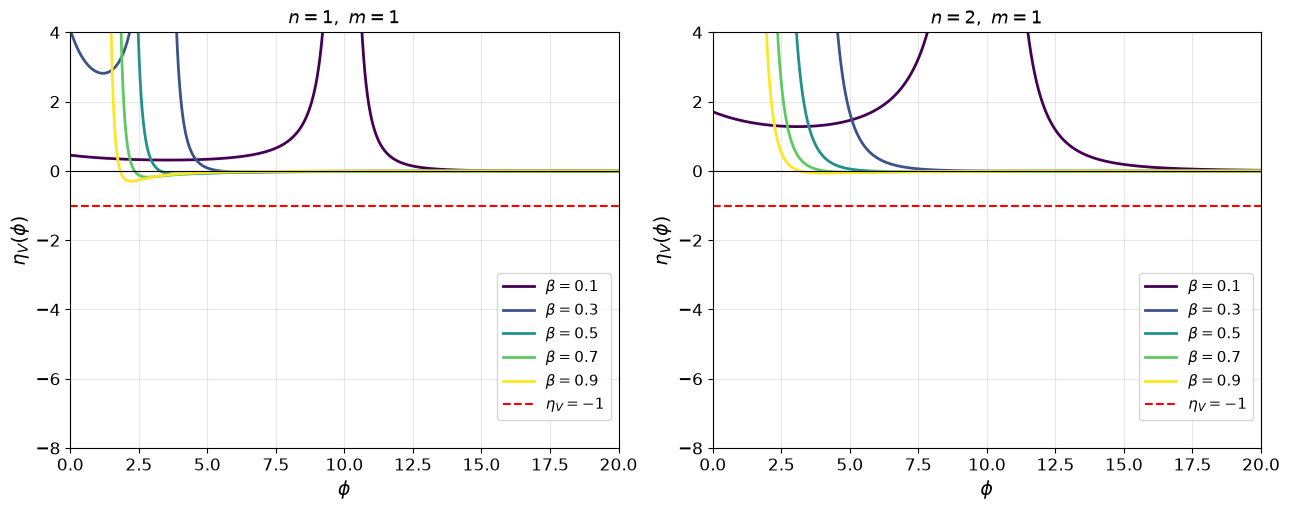}
\caption{%
The second potential slow-roll parameter $\eta_V=U^2+U_{,\phi}$, with
$U=V_{,\phi}/V$. The left and right panels correspond to $n=1,m=1$ and
$n=2,m=1$; the solid curves show $\beta=0.1,0.3,0.5,0.7,0.9$. The horizontal
lines indicate $\eta_V=0$ and $\eta_V=-1$. The divergence at
$\phi=\beta^{-1/m}$ marks the boundary of the inflationary branch
$\phi>\beta^{-1/m}$ and lies outside the region used in the analysis. In
the slow-roll region $\eta_V$ is typically negative and approaches zero
toward the plateau. For sufficiently small $\beta$, $\eta_V$ becomes
positive near the end of inflation and crosses zero at a larger field
value, as the $\beta=0.1$ curve illustrates.}
\label{fig:eta_data}
\end{figure}

The corresponding behaviour of the second slow-roll parameter is shown in \cref{fig:eta_data}. As in the previous figure, the left and right panels correspond to the $n=1$ and $n=2$ branches and the five curves in each panel represent $\beta=0.1,0.3,0.5,0.7,0.9$. On the slow-roll branch, $\eta_V$ is typically negative in the region sampled by the horizon-crossing solutions and approaches zero toward the plateau, $\eta_V\to 0$ from below at large $\phi$; this is the behaviour responsible for the red tilt $n_s<1$. However, the sign of $\eta_V$ is not uniformly negative over the entire slow-roll branch. For sufficiently small $\beta$, $\eta_V$ becomes positive near the end of inflation and crosses zero at a larger field value; the value sampled at horizon crossing can therefore be marginally positive in that regime. In the tabulated grid this occurs for the two $n=2$, $\beta=0.1$ entries, where $\eta_V$ is marginally positive and $n_s$ accordingly sits near the lower edge of the Planck scalar-tilt band (marginally below the 68\% CL lower limit for the $N=50$ entry). As with $\epsilon_V$, each curve diverges at $\phi=\beta^{-1/m}$, and this singularity lies outside the branch used in the analysis.

\subsection{Predictions for the Case $n=2$, $m=1$}

We now present results for the case $n=2$, $m=1$ over the same $N=50$--$60$ interval used for \cref{tab:results}. These results are shown in \cref{tab:results_n2}.

\begin{table}[H]
\centering
\caption{Predicted inflationary observables for
$V(\phi)=V_0[1-\exp(-(\beta\phi-1)/(\beta\phi+1))]^4$ with $n=2$, $m=1$.
Conventions as in Table~\ref{tab:results}.}
\label{tab:results_n2}
\begin{tabular}{ccccccccc}
\toprule
$N$&$\beta$ & $\phi_{\rm end}$ & $\phi_*$ & $n_s$ & $r$ & $\alpha_s$ (10$^{-4}$) & $\beta_s$ (10$^{-6}$)&$f_{\rm NL}^{\rm local}$(10$^{-3}$) \\
\midrule
$50$&0.1 & 12.39 & 25.09 & 0.9603 & 0.1169 & $-8.44$ & $-33.8$ & $16.51$\\
$60$&0.1 & 12.39 & 26.23 & 0.9673 & 0.0930 & $-5.81$ & $-19.4$ & $13.59$\\
$50$&0.3 & 5.28 & 15.15 & 0.9663 & 0.0608 & $-7.08$ & $-28.3$ & $14.03$\\
$60$&0.3 & 5.28 & 15.96 & 0.9721 & 0.0480 & $-4.89$ & $-16.3$ & $11.61$\\
$50$&0.5 & 3.70 & 12.32 & 0.9682 & 0.0436 & $-6.60$ & $-26.4$ & $13.21$\\
$60$&0.5 & 3.70 & 13.00 & 0.9736 & 0.0345 & $-4.58$ & $-15.3$ & $10.97$\\
$50$&0.7 & 2.96 & 10.81 & 0.9692 & 0.0350 & $-6.36$ & $-25.4$ & $12.81$\\
$60$&0.7 & 2.96 & 11.45 & 0.9746 & 0.0273 & $-4.34$ & $-14.5$ & $10.55$\\
$50$&0.9 & 2.52 & 9.83 & 0.9698 & 0.0297 & $-6.20$ & $-24.8$ & $12.54$\\
$60$&0.9 & 2.52 & 10.40 & 0.9750 & 0.0233 & $-4.29$ & $-14.3$ & $10.40$\\
\bottomrule
\end{tabular}
\end{table}

The final column again reports the local-shape non-linearity parameter evaluated at the numerically determined horizon-crossing field value.

Comparing these results with those in \cref{tab:results}, we observe that increasing $n$ from 1 to 2 leads to generally larger values of $r$ and smaller values of $n_s$ for the same $\beta$. The reason is that a larger $n$ makes the potential steeper during the last 60 e-folds, which enhances the tensor-to-scalar ratio and reduces the spectral index. Across the tabulated $N=50\to60$ interval, the $n=2$, $m=1$ branch spans $r\in[0.0233,0.1169]$ and $n_s\in[0.9603,0.9750]$.

\begin{figure}[htbp]
\centering
\includegraphics[width=0.95\linewidth,height=0.50\textheight,keepaspectratio]{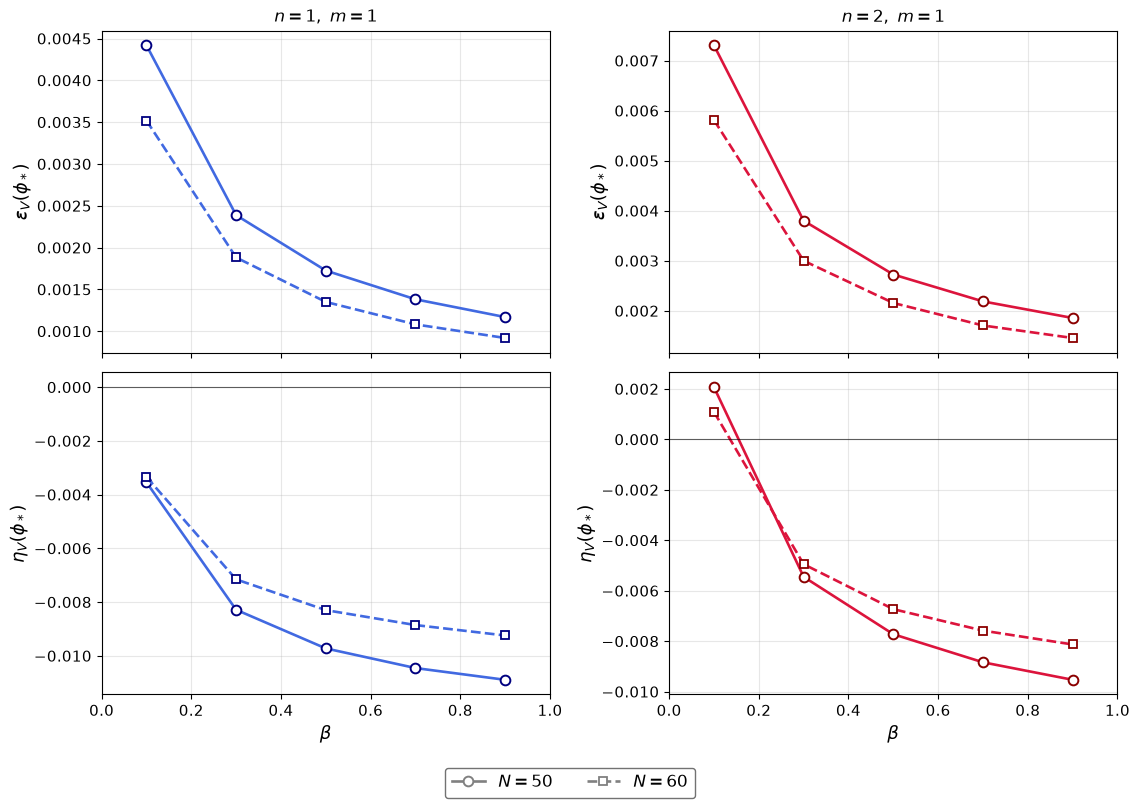}
\caption{%
The potential slow-roll parameters $\epsilon_V(\phi_*)$ (top row) and
$\eta_V(\phi_*)$ (bottom row) as functions of $\beta$ at fixed $N=50$ and
$N=60$. The left column corresponds to the $n=1$, $m=1$ branch
(\cref{tab:results}) and the right column to the $n=2$, $m=1$ branch
(\cref{tab:results_n2}); circles connected by solid lines denote
$N=50$, and squares connected by dashed lines denote $N=60$. The values are
extracted from the tabulated $n_s$ and $r$ through the exact slow-roll
relations $r=16\epsilon_V$ and $n_s=1-6\epsilon_V+2\eta_V$. In the top
panels, $\epsilon_V$ decreases monotonically with $\beta$ and the $N=50$
curve lies systematically above the $N=60$ curve. In the bottom panels the
sign of $\eta_V$ is negative at every tabulated point except the two
$n=2$, $\beta=0.1$ entries, where $\eta_V$ is marginally positive at horizon
crossing and the curve crosses zero between $\beta=0.1$ and $\beta=0.3$; the
thin horizontal line marks $\eta_V=0$. These trends quantify the parameter
dependence discussed in the text and are consistent with the ranges of $r$
and $n_s$ reported in the two tables.}
\label{fig:eps_eta_beta}
\end{figure}

To make the $\beta$-dependence of the two branches explicit, it is instructive to display the two potential slow-roll parameters $\epsilon_V$ and $\eta_V$ directly as functions of $\beta$ at the fixed horizon-crossing field values $\phi_*$ that correspond to $N=50$ and $N=60$. The values of $\epsilon_V$ and $\eta_V$ are obtained from the tabulated $n_s$ and $r$ through the exact slow-roll relations $r=16\epsilon_V$ and $n_s=1-6\epsilon_V+2\eta_V$, so the resulting curves are in one-to-one correspondence with \cref{tab:results} and~\cref{tab:results_n2}. The resulting figure is shown in \cref{fig:eps_eta_beta}. In every panel $\epsilon_V$ decreases monotonically with $\beta$, and the $N=50$ curve lies systematically above the $N=60$ curve; the sign of $\eta_V$ is negative on the slow-roll branch for all but the two $n=2$, $\beta=0.1$ entries, where it is marginally positive at horizon crossing. These features are consistent with the statement made above, that increasing $\beta$ suppresses the tensor amplitude while leaving the scalar tilt only mildly dependent on $\beta$ within the tabulated grid, and they make explicit the origin of the systematic offset between the $N=50$ and $N=60$ entries of both tables.

\subsection{Comparison with Observational Data}

The Planck 2018 inflation analysis gives $n_s=0.9649\pm0.0042$ at 68\% confidence and an upper limit $r_{0.002}<0.056$ at 95\% confidence for the tensor-to-scalar ratio at the pivot $k=0.002\,{\rm Mpc}^{-1}$ \cite{Aghanim:2018eyx}. The BICEP/Keck constraint is quoted at the different pivot $k=0.05\,{\rm Mpc}^{-1}$, with $r_{0.05}<0.036$ at 95\% confidence \cite{Ade:2021tik,BK2024}. Because these are not identical pivot definitions or identical likelihood combinations, we treat them as separate observational reference constraints rather than combining them algebraically.

ACT Data Release 6 (DR6) provides an updated CMB power-spectrum and likelihood data set. The Planck+ACT DR6 analysis finds a scalar spectral index near $n_s=0.9709\pm0.0038$ for the joint Planck+ACT combination, while the combination that includes ACT and Planck lensing together with DESI Y1 BAO gives $n_s=0.974\pm0.003$ within the baseline $\Lambda$CDM framework \cite{LouisACTDR6}. We quote these values as observational reference points rather than direct bounds on the present inflationary model, since the inferred scalar index and tensor constraints depend on the exact data combination, pivot scale, and cosmological parameterization.

\begin{figure}[htbp]
\centering
\includegraphics[width=0.95\linewidth,height=0.50\textheight,keepaspectratio]{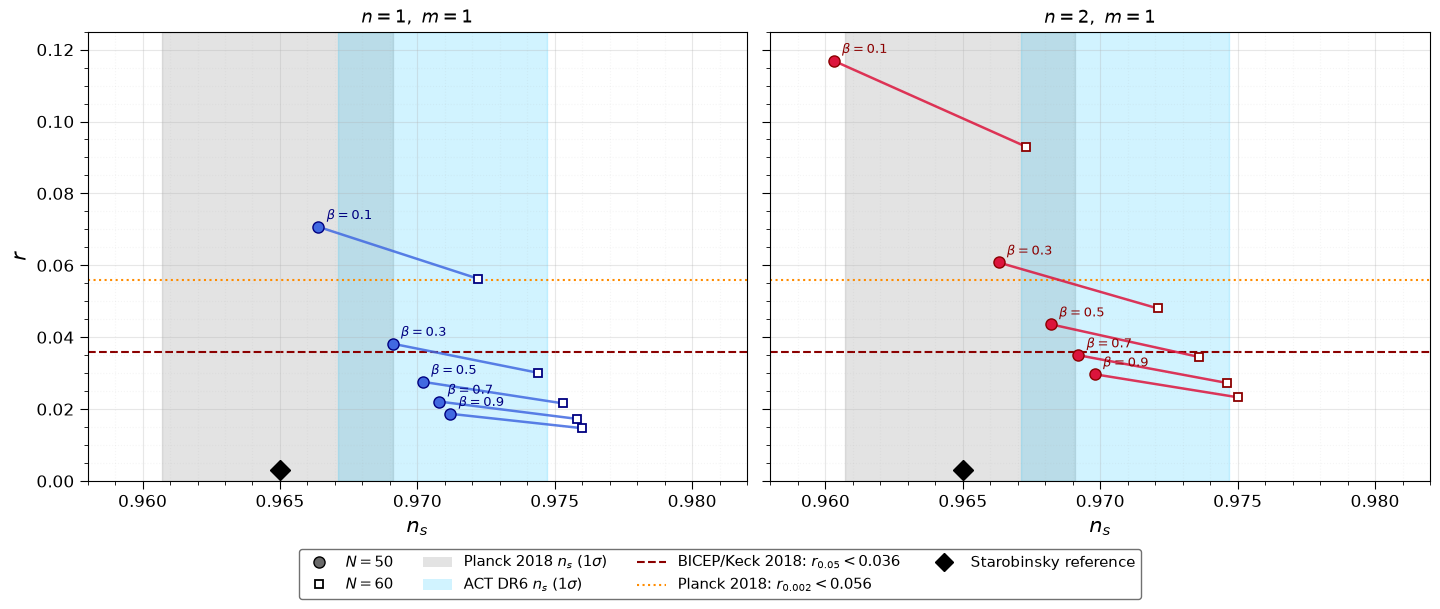}
\caption{%
Model predictions in the $(n_s,r)$ plane from \cref{tab:results}
and~\cref{tab:results_n2}.
Left panel: $n=1$, $m=1$. Right panel: $n=2$, $m=1$.
In each panel the five segments correspond to
$\beta=0.1,\,0.3,\,0.5,\,0.7,\,0.9$, labelled at their $N=50$ endpoints;
circles mark $N=50$ and small squares mark $N=60$.
The shared background shows the Planck 2018 and ACT DR6 scalar-tilt
reference intervals adopted in the observational discussion, the BICEP/Keck
2018 tensor constraint $r_{0.05}<0.036$ (red dashed), the Planck 2018
constraint $r_{0.002}<0.056$ (orange dotted), and the Starobinsky reference
point $(0.965,0.003)$ (black diamond). The tensor bounds are displayed at
their respective pivot scales and are therefore visual reference constraints,
not a single combined likelihood contour. In the $n=1$ panel, the
$\beta=0.1$ entries lie above the BK18 limit, the $\beta=0.3$ entries
straddle it, and the $\beta\ge0.5$ entries lie below it; in the $n=2$ panel,
the $\beta\le0.3$ entries lie above the BK18 limit, the $\beta=0.5$ entries
straddle it, and the $\beta\ge0.7$ entries lie below it. The highest tensor
amplitude in the grid is $r=0.1169$, at $n=2$, $\beta=0.1$, $N=50$;
the smallest scalar tilt is $n_s=0.9603$, at the same parameter point,
which lies marginally below the Planck 68\% CL lower limit of $0.9607$.
Portions of both branches overlap the Planck and ACT DR6 scalar-tilt ranges.
The figure is intended to display the model trajectories and their relation
to the quoted observational scales, rather than to define a statistically
allowed region.}
\label{fig:nsr}
\end{figure}

The overall numerical ranges obtained from \cref{tab:results} and~\cref{tab:results_n2} are
\begin{equation}
0.9664\le n_s\le0.9760,\qquad 0.0147\le r\le0.0707
\end{equation}
for $n=m=1$, and
\begin{equation}
0.9603\le n_s\le0.9750,\qquad 0.0233\le r\le0.1169
\end{equation}
for $n=2$, $m=1$. These are extrema of the tabulated parameter set and should not be read as rectangular allowed regions in the $(n_s,r)$ plane. These tabulated extrema are displayed graphically in \cref{fig:nsr}, where the two branches are shown separately in the $(n_s,r)$ plane.

The comparison is therefore most informative when expressed as a parameter-space statement. Under the BK18 tensor bound $r_{0.05}<0.036$, both branches contain values below and above the quoted limit. For the $n=1$ branch, the larger-$\beta$ entries ($\beta\gtrsim0.5$) lie below the BK18 limit, while the smaller-$\beta$ entries ($\beta\lesssim0.1$) lie above it; the intermediate $\beta=0.3$ entries straddle the limit. For the $n=2$ branch, the smaller-$\beta$ entries ($\beta\le0.3$) lie above the BK18 limit, while the larger-$\beta$ entries ($\beta\ge0.7$) lie below it; the intermediate $\beta=0.5$ entries straddle the limit. Portions of both branches have scalar tilts that fall within the central ranges inferred by Planck and ACT DR6, while the smallest $n_s$ value in the $n=2$ branch ($0.9603$, at $\beta=0.1$, $N=50$) lies marginally below the Planck 68\% CL lower limit of $0.9607$. A definitive statistical assessment requires a common-pivot likelihood analysis rather than comparison of extrema alone.

We emphasize that the present comparison is not a parameter-estimation or model-selection analysis. No posterior probability, Bayes factor, information criterion, or best-fit parameter is inferred from the displayed tables. A statistically complete analysis would require a specified Boltzmann solver and likelihood implementation, the full cosmological and nuisance parameter vector, priors, treatment of foregrounds, a common pivot convention, and a convergence criterion for the sampler. We deliberately leave those ingredients to future work rather than inferring them from the $(n_s,r)$ grid shown here.

The resulting parameter-space picture is summarized in \cref{fig:nsr}, which displays the model predictions in the $(n_s,r)$ plane in two side-by-side panels. In each panel the five segments correspond to $\beta=0.1,0.3,0.5,0.7,0.9$, with circles marking the $N=50$ endpoints and small squares the $N=60$ endpoints; the shared background shows the Planck 2018 and ACT DR6 scalar-tilt reference intervals, the BICEP/Keck 2018 tensor constraint $r_{0.05}<0.036$ (red dashed), the Planck 2018 constraint $r_{0.002}<0.056$ (orange dotted), and the Starobinsky reference point $(0.965,0.003)$ (black diamond). The figure shows that for $n=1$ the larger-$\beta$ entries ($\beta\gtrsim0.5$) lie predominantly below the BICEP/Keck bound, whereas for $n=2$ the smaller-$\beta$ entries ($\beta\lesssim0.3$) exceed it; portions of both branches overlap the central values of the Planck and ACT DR6 scalar tilts. Because the two tensor bounds are quoted at different pivot scales, the horizontal lines serve as visual reference constraints rather than a single combined likelihood contour, and the figure is intended to display the model trajectories relative to the quoted observational scales rather than to define a statistically allowed region.

\section{Theoretical Interpretation and Comparison}
\label{sec:motivation}

\subsection{Relation to Starobinsky-Type Plateau Inflation}

The most direct theoretical comparison is with plateau models such as Starobinsky inflation \cite{Starobinsky:1980te}. Both potentials approach a non-zero constant at large field values. For the present model,
\begin{equation}
X=\frac{\beta\phi^m-1}{\beta\phi^m+1}
=1-\frac{2}{\beta\phi^m}+\mathcal{O}(\phi^{-2m}),
\end{equation}
which gives
\begin{equation}
V(\phi)=V_\infty\left[1-\frac{4n e^{-1}}{(1-e^{-1})\beta\phi^m}+\mathcal{O}(\phi^{-2m})\right],
\qquad V_\infty=V_0(1-e^{-1})^{2n}.
\end{equation}
Thus the approach to the plateau is algebraic rather than exponential. More explicitly, $V_{,\phi}/V\propto\phi^{-(m+1)}$ at sufficiently large field for fixed $n$, so the slow-roll hierarchy inherits a power-law suppression. This is the principal structural distinction from the Starobinsky potential. It also explains why the present model should not be expected to reproduce the universal attractor relation for $r$ without additional assumptions: the asymptotic approach of the potential itself is different.

\subsection{Phenomenological Connection to $\alpha$-Attractors}

The present model shares with $\alpha$-attractor models the qualitative feature of a plateau, but the mathematical relation should not be overstated \cite{Kallosh:2013hoa}-\cite{Kallosh:2013yoa}. A canonical $E$-model has an exponential approach of the form
\begin{equation}
V_E(\varphi)=V_0\left[1-e^{-\sqrt{2/(3\alpha)}\,\varphi/M_{\rm Pl}}\right]^{2n},
\end{equation}
whereas the present potential has an inverse-power correction to its asymptotic plateau. Consequently, \eqref{eq:main_potential} is not an $\alpha$-attractor potential merely by taking $\beta\phi^m\gg1$. Establishing an actual $\alpha$-attractor embedding would require an appropriate non-canonical kinetic sector or an explicit field-space construction. We therefore use the comparison only phenomenologically and make no claim of an exact $\alpha$-attractor equivalence.

\subsection{Relation to $F(R)$ and Gauss--Bonnet Inflation}

There is also a useful distinction between the present canonical-potential construction and plateau inflation generated dynamically by modified gravity. In $F(R)$ gravity, for example, a higher-curvature action can be mapped under appropriate conditions to an Einstein-frame scalar theory with a non-trivial scalar potential and kinetic normalization \cite{Nojiri:2004,Capozziello:2011}. The Starobinsky potential is the classic example of this mechanism. The present model instead starts directly from a canonical Einstein-frame scalar with a prescribed potential; no higher-curvature degree of freedom is being integrated out or transformed into the field $\phi$. Similarly, scalar--Gauss--Bonnet models introduce an explicit coupling $\xi(\phi)\mathcal{G}$ and consequently modify both the background equations and the perturbation sector. Such models are therefore not dynamically equivalent to \eqref{eq:main_potential}, even when their background potentials exhibit a plateau. The comparison is useful precisely because it separates a phenomenological potential deformation from modified-gravity mechanisms that generate plateaux dynamically.

\subsection{Relation to Other Inflationary Constructions}

Exponential plateau structures also occur in supergravity and string-motivated inflationary models. In the present work, however, the rational function $X(\phi)=(\beta\phi^m-1)/(\beta\phi^m+1)$ is introduced as a phenomenological deformation. Possible realizations in supergravity, string theory, or effective field theory would require a separate ultraviolet construction. The corresponding references therefore motivate future model building rather than constitute a derivation of the potential used here.

\subsection{Swampland Considerations}

The dimensionless slope is
\begin{equation}
\frac{|V_{,\phi}|}{V}=
\frac{4nm\beta\phi^{m-1}}{(1+\beta\phi^m)^2}
\frac{e^{-X}}{1-e^{-X}}.
\end{equation}
For the slow-roll solutions this quantity is small enough for inflation to occur. This observation alone does not establish compatibility with any particular swampland conjecture \cite{Obied:2018sik}-\cite{Agrawal:2018own}, whose quantitative interpretation depends on the conjecture, the order-one constants, the field range, and the ultraviolet completion. We therefore make no claim in this paper that the model satisfies the de Sitter or distance conjecture. In particular, the field excursion should be evaluated explicitly before drawing conclusions from a distance criterion \cite{Ooguri:2006in}.

\subsection{Scope and Numerical Procedure}

The results reported here are obtained within the leading-order canonical slow-roll framework. The observational comparison is performed in the $(n_s,r)$ plane and does not constitute a global likelihood analysis. Similarly, the local non-Gaussianity quoted here is the slow-roll local estimate and not a full template-dependent bispectrum calculation. The post-inflationary reheating history is not fixed, so the conventional choice $N=50$--$60$ is used only as a controlled benchmark range. Finally, the overall normalization $V_0$ is not fixed by the shape analysis; it is determined only after an amplitude condition such as $A_s$ is imposed.

For each parameter set $(n,m,\beta)$, the calculation proceeds by selecting the large-field root of $\epsilon_V=1$, solving the e-fold equation for $\phi_*$, and evaluating the slow-roll hierarchy and the observables at that field value. The two independent forms of the e-fold equation, \eqref{eq:N_x_correct} and \eqref{eq:N_m1}, provide an analytic cross-check on the numerical integration.

\section{Conclusions and Outlook}
\label{sec:conclusions}

We have investigated a canonical single-field inflationary model described by
\begin{equation}
V(\phi)=V_0\left[1-\exp\left(-\frac{\beta\phi^m-1}{\beta\phi^m+1}\right)\right]^{2n}.
\end{equation}
The model has a non-zero asymptotic plateau, $V_\infty=V_0(1-e^{-1})^{2n}$, which is approached through inverse powers of the field. This distinguishes it from the exponential approach characteristic of the Starobinsky potential. We derived the slow-roll dynamics and used the number-of-e-folds condition to determine the horizon-crossing field value. The higher-order observables and the local non-linearity parameter were evaluated from the analytic derivatives of the potential.

Over the tabulated $N=50$--$60$ interval and $\beta\in[0.1,0.9]$, the $n=m=1$ branch spans $0.9664\le n_s\le0.9760$ and $0.0147\le r\le0.0707$, whereas the $n=2$, $m=1$ branch spans $0.9603\le n_s\le0.9750$ and $0.0233\le r\le0.1169$. Within this finite grid, larger $\beta$ values correspond to smaller tensor amplitudes, while the $n=2$ branch generally yields larger $r$ and lower $n_s$ than the corresponding $n=1$ points. These are statements about the horizon-crossing solutions and not universal fixed-field scaling laws.

The observational comparison is limited to the displayed parameter grid and should not be read as a global viability test. Planck, BICEP/Keck, and ACT DR6 constrain different combinations of parameters and use different pivot scales and likelihood choices. Parts of the parameter space have tensor amplitudes below representative current bounds, whereas other parts have $r$ above those limits. A definitive statistical assessment therefore requires a common-pivot likelihood analysis that includes the scalar amplitude normalization and the full covariance of the selected CMB and large-scale-structure data.

The theoretical comparison is likewise qualitative. The potential is plateau-like and can be compared phenomenologically with Starobinsky and $\alpha$-attractor models, but the present canonical construction does not by itself constitute an $\alpha$-attractor embedding, a power-law inflation solution, or a string-theoretic ultraviolet completion. Similarly, no claim of swampland consistency is made without a dedicated field-range and ultraviolet analysis.

Several extensions remain to be studied. A Bayesian analysis using current CMB likelihoods would determine the allowed posterior region in $(n,m,\beta)$ and test whether the model is statistically distinguishable from standard plateau models. Reheating should be included, since the mapping between the pivot scale and $N$ depends on the post-inflationary equation of state. The observed scalar amplitude $A_s$ should be used to determine $V_0$ for every parameter point; the current tables intentionally isolate the shape observables and therefore do not require a fixed numerical value of $V_0$. Finally, a dedicated cubic-action calculation would be needed to obtain the full bispectrum and equilateral or orthogonal non-Gaussianity rather than only the local slow-roll estimate used here.

The model defines a phenomenological class of generalized plateau potentials whose predictions can be confronted systematically with current and future CMB data.

\appendix

\section{Derivation of the Slow-Roll Parameters}
\label{app:slowroll}

The principal analytic expressions for the first and second derivatives of the potential, and hence for the potential slow-roll parameters, are given in \eqref{eq:first_derivative}--\eqref{eq:eta_m1}. For completeness, we summarize here the main steps leading to these expressions, together with the checks used in the numerical implementation.

Starting from the definition of $X(\phi)$ in \eqref{eq:X_definition}, application of the chain rule gives \eqref{eq:first_derivative}. Dividing that result by $V$ gives the logarithmic derivative in \eqref{eq:Vprime_over_V}, from which $\epsilon_V$ follows directly through the definition in \eqref{eq:epsilon}. Writing $U=V_{,\phi}/V$, the identity $V_{,\phi\phi}/V=U^2+U_{,\phi}$ gives \eqref{eq:eta_compact}; differentiating the analytic expression for $U$ then yields \eqref{eq:Uprime_general}. The specialized $m=n=1$ result is \eqref{eq:eta_m1}. Thus the appendix supplies the derivational logic without reproducing equations that have already appeared in the main text.

\section{Higher-Order Derivatives Used in the Calculation}
\label{app:explicit}

The quantities $f_{\rm NL}^{\rm local}$, $\alpha_s$, and $\beta_s$ are evaluated from the analytic potential. The local non-linearity parameter uses the standard squeezed-limit slow-roll expression
\begin{equation}
f_{\rm NL}^{\rm local}
=\frac{5}{12}\left(1-n_s\right)
=\frac{5}{2}\epsilon_V-\frac{5}{6}\eta_V ,
\end{equation}
evaluated at $\phi_*$. The running $\alpha_s$ is obtained from the analytic potential derivatives via \eqref{eq:alphas_slowroll}. The running of the running $\beta_s$ is evaluated from the slow-roll scaling relation $\beta_s\simeq2\alpha_s/N$ discussed in Section~2.3. This relation is exact for monomial potentials, where $\alpha_s\propto1/N^2$, and reproduces the standard flow-equation result at the precision required here. As an independent cross-check we have verified that the resulting values of $\beta_s$ are consistent with the discrete estimate $\beta_s\simeq-[\alpha_s(N{=}60)-\alpha_s(N{=}50)]/10$.

\section{Numerical Determination of $\phi_*$}

To determine the field value $\phi_*$ at which a given number of e-folds $N$ is achieved, we solve the integral equation numerically. For a given parameter set we begin by identifying all positive roots of $\epsilon_V(\phi)=1$ and then select the root that belongs to the continuous large-field branch on which horizon crossing takes place. The e-fold function in \eqref{eq:N_m1}, or equivalently \eqref{eq:N_x_correct}, is then evaluated with the lower limit at $\phi_{\rm end}$ retained and solved for the larger field value $\phi_*$ that satisfies the requested $N$. At this field value we evaluate $\epsilon_V$, $\eta_V$, and the required higher derivatives, obtaining $n_s$ and $r$ from \eqref{eq:ns_slowroll} and \eqref{eq:r_slowroll}. The remaining observables $\alpha_s$, $\beta_s$, and $f_{\rm NL}^{\rm local}$ follow from the corresponding expressions using the same $\phi_*$ and the conventions stated above.

The integration was performed using adaptive Gaussian quadrature with an absolute numerical tolerance of $10^{-6}$. The nonlinear equation for $\phi_*$ was solved after fixing the physical end-of-inflation branch. Numerical stability was checked by varying the integration tolerance and the root-finding precision. This procedure gives the numerical values reported in \cref{tab:results} and~\cref{tab:results_n2}.

\end{document}